\DeclareUnicodeCharacter{03F5}{$\varepsilon$}
\documentclass[aps,prl,twocolumn,floatfix,superscriptaddress,reprint,preprintnumbers]{revtex4-2}
\usepackage{amssymb,amsmath,amstext}                
\usepackage{graphicx}                                               
\usepackage{epstopdf}                                               
\usepackage{color} 
\usepackage[dvipsnames]{xcolor}
\usepackage{bm}                                                        
\usepackage{verbatim}
\usepackage[toc,page,titletoc]{appendix}
\usepackage[utf8]{inputenc} 
\usepackage{bbold}
\usepackage{bbm}
\usepackage{ulem}
\usepackage{braket}
\usepackage[utf8]{inputenc}
\usepackage[T1]{fontenc}
\usepackage{latexsym}
\usepackage[colorlinks=true,citecolor=blue,linkcolor=magenta]{hyperref}
\usepackage[capitalise,nameinlink]{cleveref}
\crefname{supp}{Supplement}{Supplements}
\usepackage{tikz}
\usepackage{etoolbox}  
\newcommand{\mycirc}[1]{%
  \tikz[baseline=(X.base)] \node[draw, circle, inner sep=2pt] (X) {#1};%
}
\robustify{\mycirc}

\newcommand{\vect}[1]{\mathbf{#1}}

\def\be{\begin{equation}}
\def\ee{\end{equation}}
\def\bea{\begin{eqnarray}}
\def\eea{\end{eqnarray}}

\def\bi{\begin{itemize}}
\def\ei{\end{itemize}}
\def\ben{\begin{enumerate}}
\def\een{\end{enumerate}}

\newcommand{\mbf}[1]{\mathbf{#1}}

\newcommand{\ks}[1]{{\color{black}{#1}}}

\newcommand{\ke}[1]{{\color{black}{#1}}}
\begin{document}
\title{{Photonic time crystal analogs in Bose-Einstein condensates}}
\author{Karthik Subramaniam Eswaran }
\affiliation{Szkoła Doktorska Nauk Ścisłych i Przyrodniczych, Wydział Fizyki, Astronomii i Informatyki Stosowanej, Uniwersytet Jagiello\'nski, ulica Profesora Stanisława Łojasiewicza 11, PL-30-348 Kraków, Poland}
\affiliation{Instytut Fizyki Teoretycznej, Wydział Fizyki, Astronomii i Informatyki Stosowanej, Uniwersytet Jagiello\'nski, ulica Profesora Stanisława Łojasiewicza 11, PL-30-348 Kraków, Poland}
\author{Krzysztof Sacha}
\affiliation{Instytut Fizyki Teoretycznej, Wydział Fizyki, Astronomii i Informatyki Stosowanej, Uniwersytet Jagiello\'nski, ulica Profesora Stanisława Łojasiewicza 11, PL-30-348 Kraków, Poland}
\affiliation{Centrum Marka Kaca, Uniwersytet Jagiello\'nski, ulica Profesora Stanisława Łojasiewicza 11, PL-30-348 Kraków, Poland}

\begin{abstract}
We demonstrate that {the elementary excitations of} a spatially homogeneous Bose-Einstein condensate of ultracold atoms with periodically modulated contact interactions {bear a close analogy to light waves in} photonic time crystals. In this framework, the condensate serves as a self-consistent time-varying medium, where the background mean-field gives rise to a momentum band structure for its own elementary excitations. Tailoring the topological properties of the modulation protocol, one can induce topological edge states that stabilize the system against depletion. Beyond the linear regime, the system provides an experimentally accessible route to explore nonlinear phenomena and strongly correlated quantum phases. Our results establish ultracold atomic gases as a versatile and immediate platform for investigating the physics of time-varying media, surpassing current experimental limitations in traditional photonic implementations.
\end{abstract}

\date{\today}

\maketitle

Photonic crystals are media with a periodically varying refractive index in space which gives rise to energy band structures for propagating electromagnetic waves \cite{Yablonovitch1993,photonic_crystals_book}. While the research and applications of these spatial crystals have been extensively developed over decades, a new frontier emerges when the refractive index is modulated in time rather than space: photonic time crystals \cite{Biancalana2007,Zurita2009,galiffiPhotonicsTimevaryingMedia2022,sachaTimeCrystals2020}. In these systems, the optical medium remains spatially homogeneous, but its properties change periodically in time. Consequently, while the momentum of the waves is conserved, a momentum band structure is formed. This leads to a unique phenomenon: momentum gaps do not act as forbidden zones in the traditional sense. Instead, solutions to Maxwell's equations within these gaps are exponentially amplified over time by drawing energy from the time-modulated background. \ks{Indeed, in a system externally driven in time, energy is not conserved, and an electromagnetic field can be generated by the periodically oscillating medium.} Thus, photonic time crystals provide a platform not only for studying condensed matter phenomena --- such as time-crystalline structures \cite{Lustig2018,eswaranAndersonLocalizationPhotonic2025a,sachaTimeCrystals2020} --- but also for exploring entirely new properties of momentum gaps that are fundamentally inaccessible in conventional spatial crystals \cite{lyubarovAmplifiedEmissionLasing2022,allardBroadbandDipoleAbsorption2026,baeQuantumElectrodynamicsPhotonic2025,park2025spontaneous,leeAnalogsSpontaneousEmission2026}. 

From an experimental perspective, formidable challenges remain. To realize photonic time crystals within the optical regime, the refractive index of a medium must be substantially modulated at frequencies comparable to those of light \cite{Lustig2018,galiffiPhotonicsTimevaryingMedia2022}. Achieving such strong and high-speed modulation is difficult, as most material media exhibit a limited response time, though research in this area is advancing rapidly \cite{lustigTimerefractionOpticsSingle2023a}. Furthermore, the experimental observation of nonlinear effects or strongly correlated quantum properties of the electromagnetic field within photonic time crystals does not appear to be on the immediate horizon.

In this Letter, we demonstrate that a homogeneous Bose-Einstein condensate of ultracold atoms with a periodically modulated s-wave scattering length \cite{abdullaevControllingCollapseBoseEinstein2003,clarkCollectiveEmissionMatterwave2017,zhuParametricResonanceBoseEinstein2019,kengneSpatiotemporalEngineeringMatterwave2021} serves as a \ke{close} analog to a photonic time crystal. We show that experiments exploring momentum band structures and the topological features of photonic time crystals can be implemented immediately within current ultracold atomic gas setups. Furthermore, we highlight that the atomic platform provides a highly controllable alternative to optical systems, offering a versatile environment to emulate photonic time crystal phenomena that remain exceptionally challenging to achieve in traditional optical regimes.

We begin with a mean-field description of the Bose-Einstein condensate (BEC) {of ultracold atoms} to demonstrate its {close} analogy with the classical Maxwell’s equations in photonic time crystals. We assume that the bosonic atoms form a condensate where the many-body quantum state is a product of identical single-particle wavefunctions, $\psi(\mathbf{r},t)$ \cite{Castin_LesHouches2001,Pethick2002}. The interatomic interactions are modeled by a contact potential characterized by the s-wave scattering length. Within the mean-field approximation, the dynamics of the system are governed by the nonlinear Gross-Pitaevskii equation (GPE):
\begin{equation}
\label{GPE}
i\hbar\partial_t\psi=-\frac{\hbar^2}{2m}\nabla^2\psi+g(t)|\psi|^2\psi,
\end{equation}
where $m$ denotes the atomic mass and $g(t)$ is the coupling parameter proportional to the scattering length \cite{Castin_LesHouches2001,Pethick2002}. We assume that $g(t)=g_0+g_1(t)$ consists of a stationary component, $g_0$, and a time-periodic modulation, $g_1(t)$, with a period {$T=2\pi/\omega$.} 

Equation (\ref{GPE}) admits a solution of the form $\psi_0(t)=\sqrt{n_0}e^{-i\chi(t)}$, where the probability density $|\psi_0(t)|^2=n_0$ remains constant in both time and space, corresponding to the average atomic density $n_0$ \cite{zhuParametricResonanceBoseEinstein2019}. The phase, however, evolves in time according to $\chi(t)=\frac{n_0}{\hbar}\int_0^t g(s) ds$. In this manner, we obtain a spatially homogeneous medium whose properties vary periodically in time following the modulation of $g(t)$. As we shall see, within this framework, perturbations propagate in a manner that is mathematically analogous to {linearly polarized} electromagnetic waves in photonic time crystals. 

The function $\psi_0(t)$ is a solution to the nonlinear wave equation \eqref{GPE}. To determine the stability of this solution and examine the evolution of small perturbations, we employ the Bogoliubov approach \cite{Castin_LesHouches2001,Pethick2002}. We substitute an ansatz of the form $\psi(\mathbf{r},t) = e^{-i\chi(t)}[\sqrt{n_0} + \delta\psi(\mathbf{r},t)]$ into the GPE and neglect terms of higher order than linear in $\delta\psi$. Given the spatial homogeneity of the condensate, we can expand the solutions of the linearized GPE in a plane-wave basis, $\delta\psi(\mathbf{r},t) = \sum_{\mathbf{k}} a_{\mathbf{k}}(t) e^{i\mathbf{k}\cdot \mathbf{r}}$. Consequently, we arrive at the Bogoliubov-de Gennes (BdG) equations:
\begin{equation}
i\hbar \partial_t
\begin{pmatrix}
a_{\vect k}\\
a_{-\vect k}^*
\end{pmatrix}
=
\begin{pmatrix}
\epsilon_k+g(t)n_0 & g(t)n_0\\
-g(t)n_0 & -\epsilon_k-g(t)n_0
\end{pmatrix}
\begin{pmatrix}
a_{\vect k}\\
a_{-\vect k}^*
\end{pmatrix},
\label{eq:bdg-block}
\end{equation}
where $\epsilon_k=\hbar^2k^2/2m$. Given that $g(t+T)=g(t)$, we can invoke Floquet's theorem \cite{shirleySolutionSchrodingerEquation1965,sachaTimeCrystals2020}, which guarantees that for each $\vect k$, there exist two solutions of the form:
\begin{equation}
\begin{pmatrix}
a_{\vect k}(t+T)\\
a_{-\vect k}^*(t+T)
\end{pmatrix}
=e^{-i\Omega(k) T}
\begin{pmatrix}
a_{\vect k}(t)\\
a_{-\vect k}^*(t)
\end{pmatrix},
\end{equation}
known as Floquet states, where $\Omega(k)$ are the quasi-frequencies (or quasi-energies). Without the periodic modulation of the scattering length, i.e., $g(t)=g_0$, we recover the standard Bogoliubov spectrum \cite{Castin_LesHouches2001,Pethick2002}, $\Omega(k) =\pm \Omega_0(k)$,
\begin{eqnarray}
    \Omega_0(k)=\hbar^{-1}\sqrt{\epsilon_k(\epsilon_k + 2g_0n_0)}.
\end{eqnarray} 
For small momenta, where $\epsilon_k \ll g_0n_0$, this reduces to a linear dispersion relation, $\Omega_0(k) \approx ck$, where $c = \sqrt{g_0n_0/m}$ is the speed of sound. Within this momentum range, by including a weak modulation of the scattering length, i.e., $|g_1(t)| \ll g_0$, {the BdG equations reduce to the same wave equation that governs photonic time crystals in Maxwell’s theory.} Indeed, by introducing electric displacement and magnetic induction vectors perpendicular to $\mathbf{k}$ that evolve in time as
$D(t) = [a_{\mathbf{k}}(t) + a^*_{-\mathbf{k}}(t)]/2$ and $B(t) = [a_{\mathbf{k}}(t) - a^*_{-\mathbf{k}}(t)]/2i$, and eliminating the field $B(t)$, the BdG equations yield a wave equation identical to the one describing photonic time crystals \cite{sachaTimeCrystals2020}, where $g^{-1}(t)$ plays the role of the permittivity, 
\begin{equation}
    \ddot{D}+c^2k^2\frac{g(t)}{g_0}D(t)=0.
\end{equation}
Thus, the propagation of any superposition of linearly polarized electromagnetic waves in photonic time crystals is {well} captured by excitations in ultracold gases. {On the other hand, it should be noted that the general case of arbitrarily polarized waves cannot be treated within the framework outlined here.}
For $\epsilon_k \gtrsim g(t)n_0$, the dispersion relation becomes nonlinear, and the excitations in the ultracold atomic gas behave like electromagnetic waves in a dispersive medium.

\begin{figure}[ht]
\centering
\includegraphics[width=0.9\linewidth, clip]{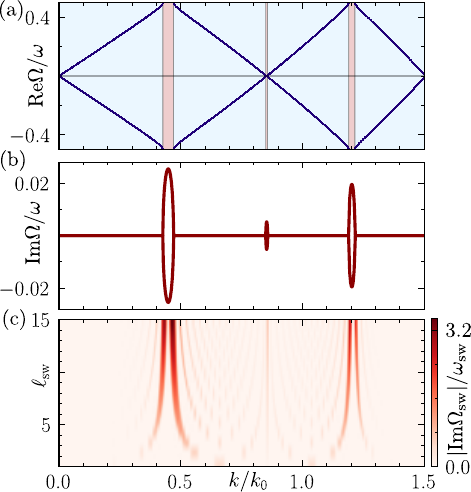}
\caption{(a) Real parts of the quasi-frequency spectrum as a function of the momentum of excited atoms for a periodically modulated $g(t)$, as defined in \eqref{gexample}. Vertical red stripes indicate momentum gaps where the quasi-frequencies are purely imaginary. {Quasi-frequencies are presented in units of $\omega=2\pi/T$, while momenta are given in units of $k_0=2\pi/(Tc)$, where $c$ denotes the speed of sound.} (b) Imaginary parts of the quasi-frequencies. Positive and negative imaginary values correspond to solutions of \eqref{eq:bdg-block} that diverge or decay exponentially in time, respectively. (c) Modulus of imaginary parts of the quasi-frequencies {$\Omega_{\rm sw}(k)$ in units of $\omega_\mathrm{sw}=\omega/2\ell_\mathrm{sw}$} when the modulation of the atomic scattering length is switched every $\ell_\mathrm{sw}$ periods between $g(t)$ and $g(t-T/2)$. This protocol leads to the stabilization of the most unstable modes at the centers of the momentum gaps. These plots are consistent with $^{87}$Rb atoms with scattering length modulated between $\simeq 5.3$~nm and $\simeq 7.4$~nm, a modulation frequency of {$1/T\simeq 800$~Hz}, and an atomic density of $n_0\simeq10^{14}$~cm$^{-3}$.}

\label{fig:bands}
\end{figure}

As an illustrative example, Fig.~\ref{fig:bands} presents the quasi-frequencies $\Omega(k)$ as a function of $k$ for the case of a square-wave modulation of the scattering length $g(t)$. Within a single period, specifically for $t \in [-T/2, T/2]$, the modulation is defined as:{
\begin{equation}
\label{gexample}
    g(t)=\begin{cases}
        g_0, & |t|\le \frac{T}{4}, \\
        1.4g_0, & \frac{T}{4} < |t| < \frac{T}{2}.
    \end{cases}
\end{equation}
}
The real-valued $\Omega(k)$ form the momentum bands characteristic of photonic time crystals. Between these bands, the quasi-frequencies become purely imaginary. The positive and negative imaginary values {$\pm i|\Omega(k)|$} describe, respectively, exponentially amplified and damped solutions in time. For {$k < 1.5 k_0$,} where $k_0 = 2\pi / (T c)$, the behavior of the system is dominated by the linear regime of the dispersion relation. For larger momenta, the system enters the nonlinear regime of the dispersion relation, and the widths of the momentum gaps progressively decrease.

If the time-periodic modulation of the scattering length is time-reversal symmetric, i.e., $g(-t) = g(t)$, the momentum bands can be characterized by a topological invariant known as the Zak phase \cite{Zak1989}. The bands presented in Fig.~\ref{fig:bands} each correspond to a quantized Zak phase factor of $\pm1$. If the periodic modulation is modified such that $g(t)$ in \eqref{gexample} is shifted by $T/2$, {$g(t-T/2)$,} the quasi-frequency spectrum $\Omega(k)$ shown in Fig.~\ref{fig:bands} remains unchanged, however, the Zak phase factor associated with the momentum bands changes sign \cite{Lustig2018}.

{
An interesting phenomenon occurs when the modulation scheme is switched from $g(t)$ to $g(t-T/2)$ during the experiment. For each $k$ within the momentum gaps, there are two solutions to the BdG equations: one growing exponentially in time with a rate $|\Omega(k)|$, and another decaying with a rate $-|\Omega(k)|$. Within every momentum gap shown in Fig.~\ref{fig:bands}, there exists a specific momentum $k$ for which the solutions before and after the switch remain identical but exchange their stability. This phenomenon is responsible for the formation of a temporal edge state at the junction between two photonic time crystals with distinct topologies \cite{Lustig2018}: a solution that initially grows exponentially begins to decay after the switch, effectively forming a localized state in time. For other momentum values within the gaps, the states that grew exponentially under $g(t)$ do not become entirely stable after the switch. However, they exhibit a greater overlap with the stable modes of the new modulation scheme than with the unstable ones. This behavior opens the possibility of stabilizing the condensate through a periodic switching of the scattering length modulation. In Fig.~\ref{fig:bands}, we illustrate how the imaginary parts of the {quasi-frequencies} depend on the switching period, $\ell_\mathrm{sw}T$, of the periodic modulation scheme.
}

To provide a comprehensive description of the experimental realization, we employ the quantum Bogoliubov approach \cite{Castin_LesHouches2001,Pethick2002}. The excitation energy of the condensate is governed by the Hamiltonian 
\begin{eqnarray}
\label{H}
    \hat H&=&\sum_{\vect k} \left[(\epsilon_k+g(t)n_0)(\hat a_{\vect k}^\dagger \hat a_{\vect k} + \hat a_{-\vect k}^\dagger \hat a_{-\vect k})\right. 
    \cr 
    &&\left.+ g(t)n_0(\hat a_{\vect k}^\dagger \hat a_{-\vect k}^\dagger+\hat a_{\vect k} \hat a_{-\vect k})\right],
\end{eqnarray}
where the creation and annihilation operators satisfy the canonical commutation relation $[\hat{a}_{\mathbf{k}}, \hat{a}_{\mathbf{k}'}^\dagger] = \delta(\mathbf{k} - \mathbf{k}')$. The Heisenberg equations of motion for the operators $\hat{a}_{\mathbf{k}}$ and $\hat{a}_{-\mathbf{k}}^\dagger$ are identical in form to \eqref{eq:bdg-block}, with the complex amplitudes $a_{\mathbf{k}}$ and $a^*_{-\mathbf{k}}$ replaced by their corresponding quantum operators.

We assume that the experiment initially begins without time-modulation, i.e. $g(t)=g_0$, and that the ultracold atoms are prepared in their ground state. In the absence of periodic driving, the Hamiltonian \eqref{H} can be brought into the diagonal form, $\hat{H}=\sum_{\vect k}\hbar\Omega_0(k)\hat b_{\vect k}^\dagger\hat b_{\vect k}+\rm const$, where the quasiparticle annihilation (creation) operators $\hat b_{\vect k}$ ($\hat b_{\vect k}^\dagger$) are linear superpositions of $\hat{a}_{\pm\mathbf{k}}$ and $\hat{a}_{\pm\mathbf{k}}^\dagger$ \cite{Castin_LesHouches2001,Pethick2002}. The ground state $|\Psi_0\rangle$ of this Hamiltonian, which acts as the quasiparticle vacuum such that $\hat{b}_{\mathbf{k}}|\Psi_0\rangle = 0$, represents the initial state prepared in the experiment.

Once the periodic modulation of the scattering length is initiated at $t=0$, the system undergoes non-trivial temporal evolution. Due to the quantum fluctuations inherent in the initial ground state, the mean occupancy of the momentum modes, $\langle \hat a_{\vect k}^\dagger\hat a_{\vect k}\rangle$, is non-zero even at $t=0$. While momenta within the bands --- where the quasi-frequencies $\Omega(k)$ are real --- exhibit only minor oscillations in occupancy, momenta falling within the momentum gaps undergo exponential growth of $\langle \hat a_{\vect k}^\dagger(t)\hat a_{\vect k}(t)\rangle$ \cite{sustaeta2025quantum,eswaranAspectsQuantumGeometry2025}.

\begin{figure}[t]
\centering
\includegraphics[width=0.9\linewidth, clip]{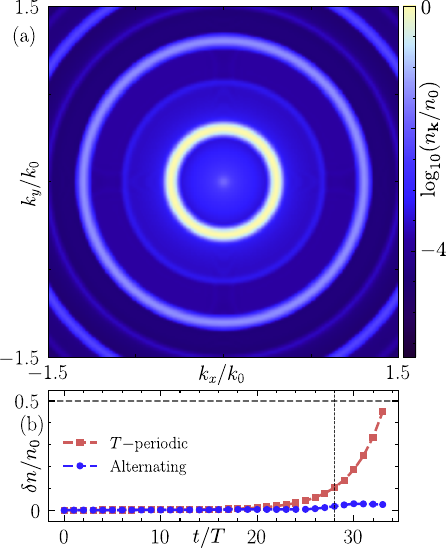}
\caption{(a) Momentum distribution in the $(k_x, k_y)$ plane for $k_z = 0$ after $28$ periods of the scattering length modulation \eqref{gexample}. The bright rings correspond to the momentum gaps shown in Fig.~\ref{fig:bands}. (b) The {red symbols show} the temporal increase in the total density {$\delta n$} of atoms depleted from the condensate, {relative to the average atomic density $n_0$,} under the periodic modulation $g(t)$ described by \eqref{gexample}. {The vertical dashed line indicates the moment in time for which the momentum distribution is presented in the top panel.} The {blue symbols represent} the results obtained when the modulation of the scattering length is switched every $6$ periods between $g(t)$ and $g(t-T/2)$. This comparison demonstrates that by switching between two topologically distinct regimes, the condensate can be stabilized. The parameters are the same as in Fig.~\ref{fig:bands}.
}
\label{fig:exp}
\end{figure}

After a sufficiently long time, once the total number of excitations $\sum_{\vect k}\langle \hat a_{\vect k}^\dagger(t)\hat a_{\vect k}(t)\rangle$ becomes comparable to the total number of atoms in the system, the condensate is depleted, and the Bogoliubov approach breaks down. Before this regime is reached, we can detect the atomic momentum distribution. {In an experiment, this is achieved by switching off the trapping box potential for atoms and allowing the cloud to expand. The box potential must be sufficiently large for the discrete momentum states to be dense enough to resolve the momentum gaps \cite{SM} --- for the parameters of Figs.~\ref{fig:bands}-\ref{fig:exp}, the linear size of the box should be at least 25~$\mu$m.} By measuring the atomic density in real space after a sufficiently long time-of-flight, the resulting distribution corresponds to the initial momentum density \cite{Pethick2002}. {Figure~\ref{fig:exp}(a)} illustrates $\langle \hat a_{\vect k}^\dagger(t)\hat a_{\vect k}(t)\rangle$ after {28 cycles} of the scattering length modulation $g(t)$ for $\vect k=(k_x,k_y,0)$. The visible rings are a signature of the momentum gaps, serving as analogs of the band gaps found in photonic time crystals.

As described above, the exponential growth of populations within the momentum gaps can be suppressed by tailoring the topological properties of the system. Figure~\ref{fig:exp}(b) illustrates the temporal evolution of the total depletion from the condensate during the modulation of the scattering length. By repeatedly switching between modulations $g(t)$ and $g(t-T/2)$, time interfaces between domains of the photonic time crystal {analog} with distinct Zak phases are created. The formation of edge states localized at these interfaces from modes deep in the momentum gap leads to a suppression of the instability. Consequently, the condensate can be driven for a long time and despite the underlying instabilities, the system resists depletion. This inherent robustness should be directly observable in experimental settings.

Investigating radiation emission by embedded atoms is closely linked to potential technological applications {of photonic time crystals \cite{lyubarovAmplifiedEmissionLasing2022,allardBroadbandDipoleAbsorption2026,baeQuantumElectrodynamicsPhotonic2025,park2025spontaneous,leeAnalogsSpontaneousEmission2026}.} Bose-Einstein condensates similarly offer a platform to study the response of photonic time crystals to excitations induced by localized radiating sources. While we have thus far considered a homogeneous condensate, experiments allow for the perturbation of ultracold atoms using a localized laser beam with a periodically modulated intensity at frequency $\omega_0$. For a laser beam detuned from the atomic resonance, this results in a localized, time-periodic potential $V(\mathbf{r},t)=\sum_{\mathbf{k}}V_{\mathbf{k}}(t)e^{i\mathbf{k} \cdot \mathbf{r}}$ experienced by the {ultracold} atoms. In the weak-perturbation limit, this term enters the BdG equations \eqref{eq:bdg-block} as an inhomogeneous source, $\sqrt{n_0}[V_{\mathbf{k}}(t), -V_{-\mathbf{k}}^*(t)]^{\rm T}$~\cite{SM}, where $V_{\mathbf{k}}(t)$ is proportional to the Fourier component of {the time derivative of} the current density induced by a localized dipole oscillating at frequency $\omega_0$ within a photonic time crystal.

In this Letter, we focus primarily on linear effects in photonic time crystals. However, ultracold atoms offer a unique platform for a self-consistent description of nonlinear phenomena and the investigation of quantum many-body correlations in the strong-interaction regime. As the condensate excitations induced by the periodic modulation of the scattering length grow significantly, a mean-field description of nonlinear effects can be obtained by moving beyond the Bogoliubov approximation and solving the full nonlinear GPE \eqref{GPE}. 

To access the regime of strong bosonic interactions, ultracold atoms loaded into an optical lattice potential \cite{Pethick2002} provide an experimentally attractive and straightforward implementation. By restricting the dynamics to the lowest energy band, the system is effectively described by the Bose-Hubbard model \cite{Pethick2002,Dutta2015}, where the ratio $J/U$ --- between the tunneling amplitude $J$ and the on-site interaction $U\propto g_0n_0$ --- emerges as the sole parameter controlling the system. Experimentally, it is often more feasible to modulate the tunneling amplitude $J(t)$ via the intensity of the lattice-forming laser beams rather than the scattering length. In the limit where the average value of $J(t)/U$ is large, the system remains in the BEC regime, where excitations are governed by the same BdG equations as in \eqref{eq:bdg-block}, with the substitutions $\epsilon_k + g(t)n_0 \to J(t)[1-\cos k] + U$ and $g(t)n_0 \to U$, where $\vect k$ represents the quasi-momentum~\cite{SM}. Here, the periodic modulation of $J(t)$ leads to the emergence of quasi-momentum bands. Conversely, in the limit $J(t)/U \to 0$, the system enters the strongly correlated regime, requiring a full description via the many-body Bose-Hubbard Hamiltonian.

In conclusion, we have demonstrated that the rich spectrum of linear phenomena typically sought in photonic time crystals can be readily implemented and explored within the versatile platform of ultracold atomic gases. {Specifically, the propagation of any superposition of linearly polarized electromagnetic waves in photonic time crystals is well captured by excitations in ultracold gases, whereas the physics of arbitrarily polarized waves lies beyond the minimal setup considered here.} Beyond emulating linear optical systems, the Bose-Einstein condensate framework provides a naturally self-consistent description of nonlinear effects, which remain a significant theoretical and experimental challenge in conventional photonics. Furthermore, our approach extends the study of time crystals into the strongly correlated quantum regime, inaccessible to classical optical media. Crucially, the proposed setups leverage standard experimental techniques in ultracold atoms, offering an immediate route to realization. While the implementation of photonic time crystals at optical frequencies continues to face substantial hurdles, our results suggest that atomic systems are poised to serve as the primary laboratory for discovering and harnessing the physics of time-varying media. 
{Realizing time reflection \cite{galiffiPhotonicsTimevaryingMedia2022}, for instance, is straightforward: a sudden quench of the scattering length causes an excitation with a given momentum to propagate at a new speed of sound, while simultaneously generating a counter-propagating excitation. Furthermore, the mapping between time-varying media and ultracold atoms establishes a reverse research direction, whereby nonlinear phenomena well known in ultracold gases can inspire new regimes in time-varying photonic media.}

{In this Letter, we restrict ourselves to the case of a purely temporal modulation of the system. Applying periodic modulation in both space and time opens up another horizon --- the experimental investigation of space-time photonic crystals \cite{galiffiPhotonicsTimevaryingMedia2022} in ultracold atomic gases.

This research was funded by the National Science Centre, Poland, Project No. 2021/42/A/ST2/00017. The numerical computations in this work were supported in part by PL-Grid Infrastructure, Grant No. PLG/2025/018837.

© 2027 American Physical Society. This is the accepted manuscript of the following article:
K. S. Eswaran and K. Sacha, \emph{“Photonic time crystal analogs in Bose-Einstein condensates”}, {Physical Review Letters}, to appear, 2027.
The final published version is available from \href{https://doi.org/10.1103/1v23-hsjr}{doi:10.1103/1v23-hsjr}. This manuscript version is posted with permission for non-commercial scholarly use.
}

\bibliography{references}

\appendix
\section*{Supplementary material}

{In this supplemental material, we describe in greater detail the linearization of the Gross-Pitaevskii equation  (GPE) and the analogy between condensate excitations and electromagnetic waves propagating in photonic time crystals. We provide calculation details for the case where the modulation of interatomic interactions reduces to a two-step protocol. We also present elements of the system's description in the presence of a localized atomic beam and discuss the case where ultracold atoms are placed in an optical lattice potential with a periodically modulated tunneling amplitude.}

{
\section{Photonic time crystals}

Let us start with Maxwell's equations for a linear non-magnetic medium,
\begin{eqnarray}
    \nabla\cdot\vect D=0, && \nabla\times \vect E=-\partial_t \vect B, \cr
    \nabla\cdot \vect B=0, && \nabla\times \vect H=\partial_t \vect D,
\end{eqnarray}
where $\vect B=\mu_0\vect H$ and $\vect D=\varepsilon(t)\varepsilon_0\vect E$, assuming that the relative permittivity changes periodically in time, $\varepsilon(t+T)=\varepsilon(t)$. Eliminating the magnetic field, we arrive at the following equation for the displacement field:
\begin{equation}
    \nabla^2\vect D-\frac{\varepsilon(t)}{c^2}\partial_t^2\vect D=0,
    \label{maxwell1}
\end{equation}
where $c=1/\sqrt{\mu_0\varepsilon_0}$. We look for plane wave solutions of the form
\begin{eqnarray}
    \vect D(\vect r,t)=\vect e_\perp D_k(t)e^{i\vect k\cdot \vect r},
    \label{displace}
\end{eqnarray}
where $\vect e_\perp \perp \vect k$, which allows us to reduce Eq.~\eqref{maxwell1} to
\begin{equation}
    \partial_t^2 D_k+c^2k^2\frac{1}{\varepsilon(t)}D_k=0.
    \label{maxwell2}
\end{equation}
Due to the time periodicity of $\varepsilon(t)$, there exist Floquet solutions to this equation of the form
\begin{equation}
    D_k(t+T)=e^{-i\Omega(k)T}D_k(t),
\end{equation}
where $\Omega(k)$ are the quasi-frequencies. In the parameter regime corresponding to photonic time crystals, real values of the quasi-frequencies $\Omega(k)$ form band structures in the momentum domain. In the momentum gaps, the quasi-frequencies are complex with a non-zero imaginary part, giving rise to solutions that exponentially grow or decay in time.
}

\section{Linearization of the GPE and analogy to photonic time crystals}
We begin with the Gross-Pitaevskii equation for a condensate wave-function $\psi(\mbf{r},t)$ with periodically varying contact interaction strength $g(t)=g(t+T)$ {and particle} mass $m$,
\begin{equation}
    i\hbar\partial_t\psi=\left[-\frac{\hbar^2}{2m}\nabla^2+{g(t)|\psi|^2} \right]\psi.
    \label{eq:sm_GPE}
\end{equation}
Defining $g(t)=g_0+g_1(t)$ so that $g_0$ denotes the interaction strength in the absence of modulation, for sufficiently weak $g_0,g_1$, we can restrict ourselves to spatially homogeneous solutions to~(\ref{eq:sm_GPE}) of the form
\begin{equation}
    \psi_0(t) = \sqrt{n_0} e^{-i\chi(t)},
    \label{eq:sm_background}
\end{equation}
where $\chi(t)=\frac{n_0}{\hbar}\int_0^t g(s)ds$ {and $n_0$ is the density of particles}. 

The condensate field $\psi_0$ plays the role of a time-varying medium for its own excitations, which can be shown as follows. Consider solutions to~(\ref{eq:sm_GPE}) obtained by small perturbations $\delta\psi(\mbf{r},t)\,e^{-i\chi(t)}$ to $\psi_0$,
\begin{equation}
    \psi(\mbf{r},t)=e^{-i\chi(t)}\left[\delta\psi(\mbf{r}, t)+\sqrt{n_0}\right].
\end{equation}
Introducing a discrete Fourier transform in the spatial coordinates, we have $\delta\psi(\mbf{r},t)={\frac{1}{\sqrt{{\cal V}}}}\sum_k a_\mbf{k}e^{i\mbf{k}\cdot\mbf{r}}$ where \ks{${\cal V}=L^3$ is the volume of the system. For a finite volume, the momentum values of the atoms (in units of $\hbar$) are integer multiples of $\pi/L$. The condition that must be satisfied is that $\pi/L$ be smaller than the width of the momentum gaps we wish to observe. Under this condition, the discrete momentum values are sufficiently dense to allow the observation of the momentum gaps.} The evolution equations for the coefficient vectors $\Phi_k\equiv \begin{pmatrix} a_\mbf{k} & a^*_{-\mbf{k}}\end{pmatrix}^\top$ then take the Bogoliubov-de~Gennes {(BdG)} form 
\begin{equation}
    i\hbar\partial_t \Phi_\mbf{k} = \left[(\epsilon_k+g(t)n_0)\sigma^z + ig(t)n_0 \sigma^y \right]\Phi_\mbf{k},
    \label{eq:sm_bdg}
\end{equation}
where $\epsilon_k=\hbar^2k^2/2m$. 

In the absence of modulation, $g(t)=g_0$, and {by diagonalizing the linear operator on the rhs of \eqref{eq:sm_bdg}} we obtain a Bogoliubov dispersion relation of the form $\hbar\Omega_0(k)=\sqrt{\epsilon_k(\epsilon_k+2g_0n_0)}$. For $k$ satisfying $\epsilon_k\ll g_0n_0$, the dispersion relation is effectively linear: $\Omega_0(k)\approx kc_0$, where $c_0=\sqrt\frac{g_0n_0}{m}$ is the speed of sound in the medium. Thus, for small $k$, one obtains an energy functional of the form $E_0=\sum_\mbf{k} \hbar \Omega_0 b^*_\mbf{k}b_\mbf{k}$, where $b_\mbf{k}$ are the normal modes of Eq.~(\ref{eq:sm_bdg}) in the absence of modulation,
\begin{equation}
    b_\mbf{k} = u_\mbf{k} a_\mbf{k} +v_\mbf{k}a^*_{-\mbf{k}}, \quad |u_\mbf{k}|^2-|v_\mbf{k}|^2=1.
\end{equation}
We can now more clearly see the analogy with photonic systems, since for sufficiently small $k$ the elementary excitations of our system are sound waves with a time-varying propagation speed, $c(t)=c_0\sqrt{g(t)/g_0}$. In this sense, $g^{-1}(t)$ plays precisely the role of the refractive index of a time-varying medium~\cite{lyubarovAmplifiedEmissionLasing2022}.

Introducing $D_k = (a_\mbf{k}+a^*_{-\mbf{k}})/\sqrt2$ and $B_\mbf{k} = (a_\mbf{k}-a^*_{-\mbf{k}})/\sqrt2i$, the evolution equations for these quadratures are given by
\begin{equation}
    \partial_t \begin{pmatrix}
        D_k \\
        B_k
    \end{pmatrix} = \hbar^{-1}\begin{pmatrix}
        0 & \epsilon_k \\
        -\epsilon_k+ 2g(t)n_0 & 0
    \end{pmatrix}  \begin{pmatrix}
        D_k \\
        B_k
    \end{pmatrix}.
\end{equation}

Eliminating $B_k(t)$, we have for small $k$,
\begin{equation}
    \partial^2_t D_k + c_0^2k^2 \ks{\frac{g(t)}{g_0}} D_k =  0.
    \label{becwaveeq}
\end{equation}
\ks{Comparing this equation with Eq.~\eqref{maxwell2}, we see that it is identical in form to the equation for the displacement field in a time-varying optical medium where $g(t)/g_0$ plays the role of the inverse of the relative permittivity. Knowing the solutions to Eq.~\eqref{becwaveeq}, we can determine the spatiotemporal behavior of the probability density of observing an atom in space:
\begin{eqnarray}
|\psi(\vect r,t)|^2
&\approx&
n_0+\sqrt{n_0}\left[\delta\psi(\vect r,t)+\delta\psi^*(\vect r,t)\right]
\cr &&
\cr
&=& n_0+\sqrt{\frac{2n_0}{\cal V}}\sum_{\vect k} D_k(t)e^{i\vect k\cdot \vect r},
\end{eqnarray}
where only linear corrections have been taken into account. This directly resembles the solution for the displacement field of a linearly polarized wave in photonic time crystals, cf. Eq.~\eqref{displace}.}

\section{The two-step modulation protocol}
The operator on the rhs of \eqref{eq:sm_bdg} depends periodically on time. Thus, we may use the Floquet theorem and look for solutions of \eqref{eq:sm_bdg} in the form of $\Phi_{\vect k}(t+T)=e^{-i\Omega(k)T}\Phi_{\vect k}(t)$ \cite{shirleySolutionSchrodingerEquation1965}.
As an example let us consider the symmetric two-step modulation parametrized as
\begin{equation}
\label{eq:sm_gexample}
    g(t)=\begin{cases}
        g_a, & |t|\le \frac{T}{4}, \\
        g_b, & \frac{T}{4} < |t| < \frac{T}{2}.
    \end{cases}
\end{equation}
Clearly, $g(-t)=g(t)$, or, defining $(m-1/2)T<t<(m+1/2)T$ as the m$^\mathrm{th}$ temporal unit cell, one has an inversion center at each period of the drive. The single-period evolution operator for this modulation satisfying $M_{k}\Phi_{k}(0)=e^{-i\Omega(k)T}\Phi_{k}(T)$ can be written in the form
\begin{equation}
    M_k = e^{-iH_aT/4}e^{-iH_bT/2}e^{-iH_aT/4},
\end{equation}
where $H_\mu(k) = (\epsilon_k+g_\mu n_0)\sigma^z+ig_\mu n_0 \sigma^y$, for $\mu=a,b$. The time-inversion symmetric partner of $M_k$ is then obtained by taking $t\to t+T/2$ in Eq.~(\ref{eq:sm_gexample}), or 
\begin{equation}
    \widetilde{M}_k = e^{-iH_bT/4}e^{-iH_aT/2}e^{-iH_bT/4}
\end{equation}
It can be easily shown that $M_k$ and $\widetilde{M}_{k}$ are iso-spectral, however they generically have distinct eigenvectors. Furthermore, the Zak phase factor \cite{Zak1989} associated with each isolated momentum band of $\widetilde{M}_k$ is of opposite sign of that of the corresponding band of $M_k$. The temporal `edge state' described in the main text corresponds to a state localized at the time instant between two such modulations, for a specific $k=\kappa$ in each gap, such that $M_\kappa$ and $\widetilde{M}_\kappa$ have the same eigenvectors corresponding to opposite imaginary quasi-frequencies.

\section{Density-coupled radiating source as an emitter}
We now turn to the description of a radiating source, which can be realised for example with a focused laser beam, periodically-modulated in time, that creates a localized external potential for atoms $V(\vect r,t)=\sum_{\vect k}V_{\vect k}(t)e^{i\vect k\cdot\vect r}$. In second quantization {formalism}, this leads to an inhomogeneous term {in the Hamiltonian} of the form
\begin{equation}
\begin{split}
    \hat{H}_\mathrm{src} &= \int d^d\mathbf{r} \,\hat{\psi }^\dagger(\mbf{r})V(\mathbf{r},t)\hat{\psi}(\mbf{r}) \\
    &\approx n_0V_0(t) + \sqrt{n_0}\sum_\mbf{k} (V_\mbf{k}(t) e^{i\mbf{k}\cdot \mbf{r} }\hat{a}_\mbf{k}+\mathrm{h.c.}),
\end{split}
\end{equation}
where $\hat{\psi}(\mbf{r},t)=n_0+\sum_\mbf{k} a_\mbf{k}e^{i\mbf{k}\cdot\mbf{r}}$ and we neglect sub-leading terms corresponding to excitations scattering off {the localized potential $V(\vect r,t)$ \cite{Castin_LesHouches2001}. The potential $V(\vect r,t)$ can be treated as an impurity embedded in the Bose-Einstein condensate.} It is important to note that subleading terms may become relevant when the depletion is considerable. As long as this is not the case, we need retain only the inhomogeneous term and the dynamics of excitations are governed by
\begin{equation}
    i\partial_t \hat\Phi_\mbf{k} = {\cal H}_\mbf{k}\hat{\Phi}_\mbf{k}+ \sqrt{n_0}\begin{pmatrix}
        V_\mbf{k}(t)e^{} & -V^*_{-\mbf{k}}(t)
    \end{pmatrix}^\top,
    \label{eq:sm_source}
\end{equation}
where ${\cal H}_k$ denotes the dynamical matrix in the absence of the impurity~(\ref{eq:sm_bdg}). This form is precisely analogous to an emitter or current source in a time-varying medium.

\section{Derivation of the optical lattice model}
Here, we briefly derive the BdG equations for a weakly-interacting condensate in an optical lattice with a periodically modulated tunneling amplitude. {For simplicity, we restrict our focus to ultracold atoms in a 1D optical lattice, with the extension to 3D being straightforward.} In this case, it is more convenient to start from a quantum description in terms of the one-dimensional translationally-invariant Bose-Hubbard model \cite{Dutta2015},
\begin{equation}
    \hat{H}=-J(t)\sum_{j} ( \hat{c}^\dagger_{j+1}\hat{c}_j + \mathrm{h.c.})+\frac{U}{2}\sum_j \hat{n}_j (\hat{n}_j-1)
    \label{eq:sm_bhm}
\end{equation}
where $J(t)$ denotes the tunneling amplitude, $U\propto g_0n_0$ denotes the strength of onsite quartic interactions, $\hat{c}_i(\hat{c}_i^\dagger)$ annihilates (creates) an ultracold atomic boson at site $i$ of the optical lattice, and $\hat{n}_i=\hat{c}^\dagger_i\hat{c}_i$ denotes the occupation at site $i$. The simple (extended) Bose-Hubbard model presented in Eq.~(\ref{eq:sm_bhm}) corresponds to restricting ourselves to a single band and, consequently, to neglecting non-inertial terms arising due to the time-dependence of the Wannier-state basis~\cite{lacki_fast_2013} used to construct the tight-binding model. This model has a $U(1)$ symmetry corresponding to conservation of total boson number. Suppose that $J_0$ is the tunneling amplitude in the absence of any modulation, so that $J(t)=J_0+J_1(t)$. When $|J_0| \gg U$, the zero-temperature ground-state of the undriven system spontaneously breaks the $U(1)$ symmetry and it lies in the superfluid phase, characterized by a nonzero value of the local order parameter $\Phi_i\equiv \langle{\hat{c}_i}\rangle$. We can then obtain a mean-field description using the Hartree-like decoupling, $\hat{c}_i=\hat{a}_i+\Phi_0$, where $\langle{\hat{a}_i}\rangle=0$. The mean-field $\Phi_0(t)=\Phi_0(t+T)$ is then obtained by cancellation of terms linear in $\hat{a}_i$ or equivalently by minimizing the energy functional obtained by letting $\hat{c}_i\to\Phi_0$. Introducing the  discrete Fourier transform $\hat{a}_j\equiv \frac{1}{\sqrt{L}} \sum_k e^{ikj}\hat{a}_k$, where $L$ is the system size, and retaining terms of quadratic order, we have
\begin{equation}
    H_2= \sum_k A_k(t) \hat{a}^\dagger_k \hat{a}_k + B (\hat{a}_k\hat{a}_{-k} + \mathrm{h.c.}),
\end{equation}
where $A_k(t) = 2J(t)(1-\cos{k})+Un_0$, and $B=Un_0$. The Bogoliubov-de~Gennes equations are then obtained as
\begin{equation}
    i\hbar\partial_t \Phi_\mbf{k} = \left[A_k(t)\sigma^z + iB\sigma^y \right]\Phi_\mbf{k},
\end{equation}
which are indeed analogous to Eqs.~(\ref{eq:sm_bdg}), and give rise to quasimomentum bands. As a quick test, the instantaneous Bogoliubov spectrum in this case takes the form $\omega_k(t) = \sqrt{\epsilon_k(t)(\epsilon_k(t) + 2Un_0)}$, where we define the time-dependent dispersion $\epsilon_k(t) = 2J(t)(1-\cos{k})$. Then, in the phononic regime $\epsilon_k(t)\ll Un_0$, we have $\omega_k(t)\approx c_0 \sqrt{J(t)/J_0} |k|$, where $c_0=\sqrt{J_0Un_0}$ is the speed of sound in the un-modulated condensate.

\end{document}